\documentclass{article}

\usepackage{arxiv}

\usepackage[utf8]{inputenc}
\usepackage[T1]{fontenc}
\usepackage{amsmath,amsfonts,amssymb}
\usepackage{amsthm}
\usepackage{graphicx}
\usepackage{placeins}
\usepackage{flafter}
\usepackage{booktabs}
\usepackage{array}
\usepackage{xurl}
\usepackage{microtype}
\usepackage[numbers,sort&compress]{natbib}
\usepackage{hyperref}

\theoremstyle{plain}
\newtheorem{remark}{Remark}

\title{Multi-Scale Persistent Homology for Competitive Collective Systems}

\author{
 Rowan Brown \\
  Swansea University \\
  \texttt{m.r.brown@swansea.ac.uk}
}

\begin{document}
\maketitle

\begin{abstract}
Competitive collective systems, including sports teams contesting a
pitch, organise at several named levels at once: individuals, small
groups, and a system-wide envelope. Persistent homology records
connected components ($H_0$) and loops ($H_1$) as a distance parameter
grows. On the full point cloud those levels mix in one diagram, so a
change cannot be assigned to a level. This paper asks whether the
homology can be made scale-attributable: each diagram belonging to one
organisational level.
The levels are named by how many groups they contain, not by an assumed
length. A cutoff sweep then recovers those distances from the
group-count curve. Hierarchical clustering at those recovered lengths
reduces the cloud to centroids, and Vietoris--Rips persistence is
computed on the centroids.
On ten professional football matches (broadcast tracking at 10~Hz,
positions in metres), the named group-count targets are met at
individual ($2.75$~m), tactical ($11.75$~m), and team ($23.0$~m).
At the team cutoff, four centroids occur in 141 of 436{,}648 frames
(a loop needs four vertices); none of those frames carries a loop. Loops appear at the individual level in
$96.5\%\pm 1.5\%$ of frames (mean bar length 1.886~m) and at the
tactical level in $18.8\%\pm 6.5\%$ (mean bar length 3.411~m). On the
primary match, every finite $H_1$ bar has a simple-cycle
representative, present at birth by construction, and the two levels
carry distinct information.
Applying the pipeline to another bounded competitive system requires
re-deriving the interaction lengths, which is not tested here.
\end{abstract}


\section{Introduction}

\subsection{Background}
\label{sec:background}

Collective systems of agents in space are typically hierarchically
organised. Starling murmurations, fish shoals, and insect swarms, for
example, show individuals, local groups, and a system-wide envelope at
once \citep{sumpter2006}. Understanding how those organisational levels
interact is a standing challenge in applied mathematics, and one that
high-frequency spatial tracking data is increasingly able to inform
\citep{herbertread2011}.

Competitive collective systems are a subset of that class: agents
distributed in a bounded domain, coordinating internally while
responding to an opponent. Examples that share this structure are
autonomous vehicle fleets sharing road space, opposing crowd flows at
transport hubs, predator--prey populations in an ecosystem, and sports
teams contesting pitch or court territory.

Agents in such systems can arrange themselves in ring-like formations
that enclose empty space: milling in a fish school, a vortex in a
swarm, or, in the competitive subset, encirclement of an opponent.
These arrangements are important to identify because enclosure is a
distinct mode of organisation, not a change in density or alignment.
A loop holds a region of space, whether that region is an empty core or
the space denied to an opponent. Conventional geometric summaries,
including convex-hull area, nearest-neighbour distance, and
polarisation, capture dispersion and alignment \citep{sumpter2006} but
do not directly quantify this loop structure.

Persistent homology, a central tool of topological data analysis (TDA),
records connected components ($H_0$) and loops ($H_1$) as a distance
parameter grows
\citep{edelsbrunner2002,edelsbrunner2010,carlsson2009,munch2017,chazal2021}.
A filtration of simplicial complexes indexed by that parameter tracks
the birth and death of those features. Each feature is recorded as a
bar: the interval from the distance at which it appears (birth) to the
distance at which it disappears (death) \citep{ghrist2008}. The length
of the bar distinguishes a stable enclosure from a fleeting coincidence
of positions. The collection of bars is the persistence diagram
\citep{cohensteiner2007}. Efficient computation via the Vietoris--Rips
filtration is due to \citet{bauer2021ripser}; persistence landscapes
provide a functional representation for later statistical analysis
\citep{bubenik2015}.

Persistent homology has recovered cavities in protein atom clouds that
mark flexibility and folding \citep{xia2014}. It has identified
medium-range order in amorphous solids that conventional crystallography
does not resolve \citep{hiraoka2016}. In biological aggregation models
it has shown that distinct swarming organisations appear at different
filtration values \citep{topaz2015}. The same single-parameter
construction, applied directly to a hierarchically organised multi-agent
point cloud, raises the measurement difficulty treated in
Section~\ref{sec:scaleconflation}.

\subsection{The Scale Conflation Problem}
\label{sec:scaleconflation}

A single-parameter Vietoris--Rips filtration on the full point cloud
records features at many filtration values in one persistence diagram.
Bars born at different distances therefore occupy the same object,
whether they arise from local proximity, small-group arrangement, or
system-wide organisation. If that mixing is not recognised, and the
diagram is read as if the cloud had a single organisational level,
features from distinct levels are treated as commensurate. A change in
the diagram then cannot be assigned to a level: it may be a local
rearrangement, a change in group structure, or a change in the system
envelope, and those alternatives are not distinguished. Counts and
persistence summaries inherit the same ambiguity.

Applied studies make that mixing visible without removing it.
Component and loop counts (Betti numbers) from biological aggregation
models, plotted against simulation time and filtration value, show
that distinct swarming organisations appear at different filtration
values \citep{topaz2015}, and the display remains one mixed summary. A parallel construction computes
Vietoris--Rips features on multi-agent snapshots and yields a
topological time series at a chosen scale \citep{gu2022}. The series
can detect change points, but it does not decompose the cloud by
organisational level.

More general responses exist, but neither returns a
scale-attributable diagram. Multiparameter persistence treats several
scales as simultaneous algebraic parameters \citep{botnan2022}. The
output is a module in several filtration parameters, not a single
persistence diagram that names an organisational level. The
construction is at present computationally feasible only on clouds far
smaller, and sampled far more slowly, than a video-rate cloud of a few
dozen agents. Persistent homology of multiscale clusterings, by
contrast, analyses the hierarchy produced by the clustering itself
\citep{schindler2023}. The output is a topological summary of how
partitions merge as the cutoff varies, not a diagram of loops among
units at one chosen level.

The methods above leave that mixing in place: a bar records when a loop
closes, not which organisational level enclosed it. In a competitive
collective system those levels are named (individual, small group,
envelope), so a superimposed diagram cannot attribute an $H_1$ feature
to a named organisational level, or assign a change in the diagram to
one level rather than another. This paper asks whether that homology
can be made scale-attributable on a competitive collective system:
each diagram belonging to one organisational level.

\subsection{Contributions}

Section~\ref{sec:scaleconflation} leaves a concrete question: whether
persistent homology can be made scale-attributable on a competitive
collective system. This paper answers that question by changing the
input rather than slicing bars of one diagram.

The pipeline has three steps. First, a cutoff distance $\delta$ groups nearby agents and each group is replaced by its centroid. The reduced cloud represents one organisational level, named by how many groups it contains. The value of $\delta$ is not assumed from the class. It is read from the group-count curve (Section~\ref{sec:cutoffselection}). Second, Vietoris--Rips persistence is computed on the centroids, with the filtration running to the diameter of the reduced cloud (Section~\ref{sec:filtrationextent}). Third, each finite $H_1$ bar is given the 1-cycle returned by the boundary-matrix reduction, which is present at birth by construction (Section~\ref{sec:cycles}). Neither clustering
nor that extent rule is algebraically new
\citep{carlsson2010clustering,schindler2023}; the content is that the
combination remains effective on a real, high-frequency, noisy point
cloud.

We test the pipeline on football broadcast tracking: the positions of
all 22 players at $10$~Hz from televised professional matches, as
$(x,y)$ coordinates in metres on a standard pitch model, for ten
A-League matches from the SkillCorner open repository
(Section~\ref{sec:data}). Four questions organise the results, and each
is answered in turn:

\begin{enumerate}
\item\label{q:levels} Can the organisational levels be recovered from
the group-count curve rather than assumed as lengths in metres
(Section~\ref{sec:scaleh0})?
\item\label{q:homology} Does scale-attributable persistent homology
then detect \texorpdfstring{$H_1$}{} loop structure at those levels, does
each finite bar on the primary match have a simple-cycle representative
that can be drawn in space, and how does detection change with
the cutoff
(Sections~\ref{sec:h1detection}--\ref{sec:sensitivity})?
\item\label{q:distinct} Where loops appear at more than one level, do
those levels carry distinct rather than redundant information
(Section~\ref{sec:complementarity})?
\item\label{q:validity} Do the topological features track on-ball match
events, as a construct-validity check only
(Section~\ref{sec:eventcorr})?
\end{enumerate}

Spatial analysis of team sport is surveyed by
\citet{gudmundsson2017}. Network approaches include
\citet{grund2012} and \citet{buldu2018}.
Together these cover pitch-control models and network metrics on
passing and collective structure. They complement the present pipeline
but do not quantify two-dimensional enclosure through persistent
homology. To our knowledge, no prior work combines cutoff-selected
organisational levels with persistent homology for a competitive
collective system, or recovers the resulting regimes on high-frequency
tracking across multiple independent recordings.

\section{Methods}

\subsection{Data}
\label{sec:data}

The primary single-match analysis uses SkillCorner open broadcast
tracking data \citep{SkillCorner2024}, match ID 1996435 (Sydney FC
versus Adelaide United, A-League 2024/25). Positions are recorded at
10 frames per second as $(x, y)$ coordinates in metres on a standard
football pitch model. Only frames with complete 22-player coverage are
retained, which yields 43{,}531 frames (approximately 72 minutes at
this sampling rate). The multi-match sample comprises that match and
nine further A-League matches from the same repository. Each match
contributes approximately 39{,}000--49{,}000 complete frames, and the
ten matches together give 436{,}648 frames. SkillCorner match IDs and
fixtures are listed in Supplementary Table~\ref{tab:matches}.

Consecutive complete frames share nearly the same configuration, so
the full stream is not treated as a sequence of independent snapshots.
Connected-component and loop summaries are estimated on a uniform
subsample instead. Write $t$ for the time of a complete frame
in the native stream. The same operational rule is used on every
match: list the complete 22-player frames, set the stride to
$\lfloor N/150\rfloor$, and retain 150 frames. Write $\tilde{t}$ for a
time retained by that rule, and $\tilde{T}$ for the set of such times
on one match, so $|\tilde{T}|=150$. On the primary match
$N = 43{,}531$, so the stride is 290 frames ($\approx 29$~s). Across
ten matches the sampled times give 1{,}500 frames.

This subsample limits temporal pseudo-replication but does not remove
a second dependence: opposition couples successive positions
(competitive dependence), an inference problem not treated here. Nor
can the subsample resolve formation or dispersion of loops between
samples. Event association is a
construct-validity check, not a dynamical model, and it does not use
$\tilde{T}$. Topology for that check is computed on every tenth
complete frame (1~Hz). Supplementary Figure~\ref{fig:acf} records the
autocorrelation of those 1~Hz summaries on the primary match, as a
diagnostic. The figure does not determine the subsample
$\tilde{T}$.

\subsection{Hierarchical clustering}
\label{sec:clustering}

On this corpus the named organisational levels of
Section~\ref{sec:scaleconflation} (individual, small group, envelope)
are instantiated as individual, tactical, and team. Each level is
named by how many groups it contains. The cutoff $\delta$ that
selects it is read from the group-count curve in
Section~\ref{sec:cutoffselection}.

\begin{figure}[t]
\centering
\includegraphics[width=\textwidth]{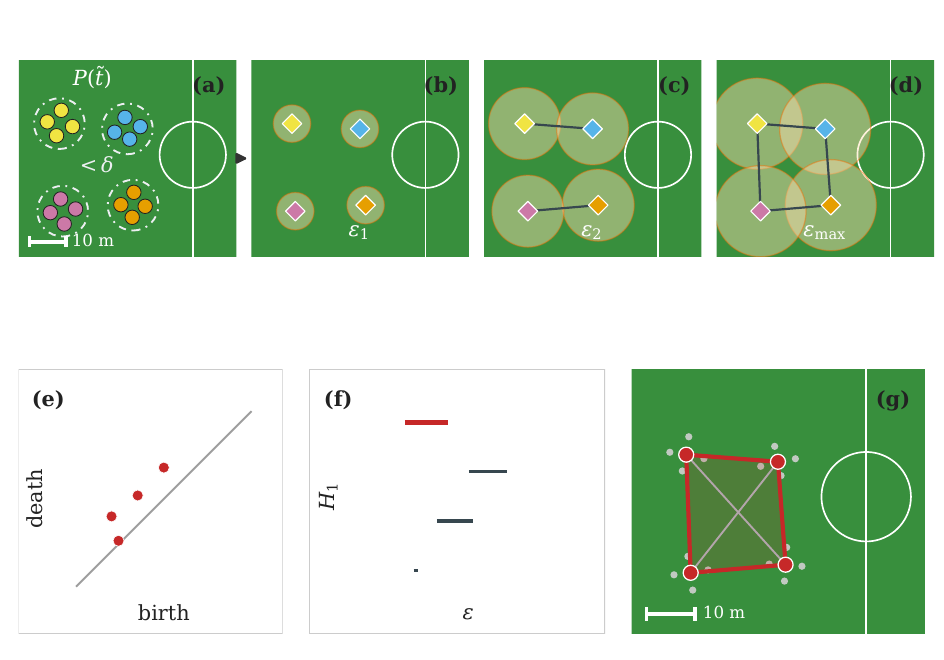}
\caption{Analysis pipeline on a bounded domain (schematic geometry on
a football pitch; each panel shows the step and its output).
\textbf{(a)}~Colour-coded local groups in
\texorpdfstring{$P(\tilde{t})$}{}
with dashed \texorpdfstring{$\delta$}{}-disks and a representative
gap \texorpdfstring{$<\delta$}{} (Section~2.2).
\textbf{(b)}--\textbf{(d)}~Vietoris--Rips on the cluster centroids
\texorpdfstring{$\tilde{P}(\tilde{t})$}{} at three increasing
\texorpdfstring{$\varepsilon$}{} up to the diameter of
\texorpdfstring{$\tilde{P}(\tilde{t})$}{} (Section~2.4).
\textbf{(e)}~Finite \texorpdfstring{$H_1$}{} birth--death pairs.
\textbf{(f)}~The same pairs as a barcode.
\textbf{(g)}~The 1-cycle returned by the boundary-matrix reduction for an \texorpdfstring{$H_1$}{} pair
(Section~2.5); grey diagonals enter at death. Figure~\ref{fig:cycles} shows the cycle step on real
tracking data.}
\label{fig:pipeline}
\end{figure}

Figure~\ref{fig:pipeline} summarises the pipeline of
Sections~\ref{sec:clustering}--\ref{sec:cycles}. The pipeline is
applied at the sampled times $\tilde{t}\in\tilde{T}$ of
Section~\ref{sec:data}. The input is the point cloud
$P(\tilde{t}) = \{p_1(\tilde{t}), \dots, p_{22}(\tilde{t})\}
\subset \mathbb{R}^2$.

Single-linkage hierarchical clustering is applied at a cutoff
distance $\delta > 0$. It partitions $P(\tilde{t})$ into clusters
$C_1, \dots, C_k$ in which every pair of points is connected by a
chain of pairwise distances not exceeding $\delta$. Each cluster is
replaced by its centroid, giving the reduced point cloud
\[
\tilde{P}(\tilde{t})=\left\{\bar{c}_j : \bar{c}_j=\frac{1}{|C_j|}\sum_{p\in C_j} p,\ j=1,\dots,k\right\},
\]
and persistent homology is then computed on $\tilde{P}(\tilde{t})$
rather than on $P(\tilde{t})$. Write $k$ for the number of connected
components (clusters) after that step; at filtration zero on the
centroid cloud, $k=\beta_0=\dim H_0$.

Complete-linkage and Ward's method are not used for the headline
analysis. Their effect on $H_1$ counts is examined in
Section~\ref{sec:limitations}. Team identity is withheld as an input,
so the partitions are spatial rather than labelled by side.

\subsection{Cutoff selection}
\label{sec:cutoffselection}

As the cutoff lengthens, nearby agents merge and the mean number of
groups falls. Each organisational level takes its distance from the
point on that curve where the group count named in
Section~\ref{sec:clustering} is reached.

A complete frame has $n=22$ agents. The sweep uses every complete
22-player frame of the ten matches in Supplementary
Table~\ref{tab:matches} (436{,}648 frames). The grid is
$\delta\in[0.25, 40.0]$~m at $0.25$~m steps (160 points). No random
window is drawn, and epoch lengths are not mixed. Clustering is
single-linkage, and team labels are unused.

Let $\overline{k}(\delta)$ denote that curve: the mean group count
at cutoff $\delta$, pooled over those frames. Let $P(k\ge 4;\delta)$
be the fraction of frames with at least four groups. The three
inversion rules are then as follows:

\begin{itemize}
\item individual: largest $\delta$ with $\overline{k}(\delta)\ge n-3=19$;
\item tactical: $\delta$ minimising
$|\overline{k}(\delta)-5|$, among candidates with
$P(k\ge 4;\delta)\ge 0.5$;
\item team: smallest $\delta$ with $\overline{k}(\delta)\le 2$.
\end{itemize}
Ties take the smaller $\delta$. Each target is a statement about the
number of groups, not about distance. The individual target
$n-3=19$ leaves most agents resolved individually. The tactical
target $5$ is a handful of coordinating groups. The rule also requires
$k\ge 4$ in at least half of frames, because a Vietoris--Rips loop
needs at least four vertices: three pairwise-connected vertices span a
2-simplex as soon as the last edge enters
(Remark~\ref{rem:teamnull}). The team target $2$ is at
most two spatial envelopes.

On this corpus the inversion returns $2.75$~m, $11.75$~m, and
$23.0$~m. Pooled mean group count at those cutoffs is $19.31$,
$5.06$, and $1.98$. Inverting each match separately gives
$2.80\pm 0.20$~m, $11.80\pm 0.35$~m, and $22.98\pm 0.72$~m
(mean $\pm$ s.d.\ across matches). Acceptance requires every match's
mean $\overline{k}$ at the pooled cutoff to lie in $[15, 22]$,
$[4, 10]$, and $[1, 2.5]$ respectively. All ten matches lie inside
those bands.

The curve is asymmetric. Nearby agents merge quickly, at about
$1.6$ groups per metre from $\overline{k}=19$ to $5$, whereas the
remaining large between-group gaps resist merging, at about
$0.27$ groups per metre from $5$ to $2$. Because the curve flattens,
the team cutoff sits far out at $23.0$~m and still returns two
spatial envelopes. Team labels are withheld, so the partition is
spatial; agreement with the two sides was not tested.

Clustering-quality diagnostics (Calinski--Harabasz, silhouette, and
Shannon entropy of cluster sizes) are recorded on a deterministic
1~Hz subset (every 10th complete frame). Silhouette is omitted when
$k=1$; it is not coded as 0. Those curves are alternatives, not
adopted cutoffs, and are reported in Supplementary
Figure~\ref{fig:diagnostics}. Figure~\ref{fig:cutoff} shows the
estimator and its spatial realisation.
Section~\ref{sec:sensitivity} reports how tactical $H_1$ detection
responds to the cutoff choice.

\begin{figure}[t]
\centering
\includegraphics[width=\textwidth]{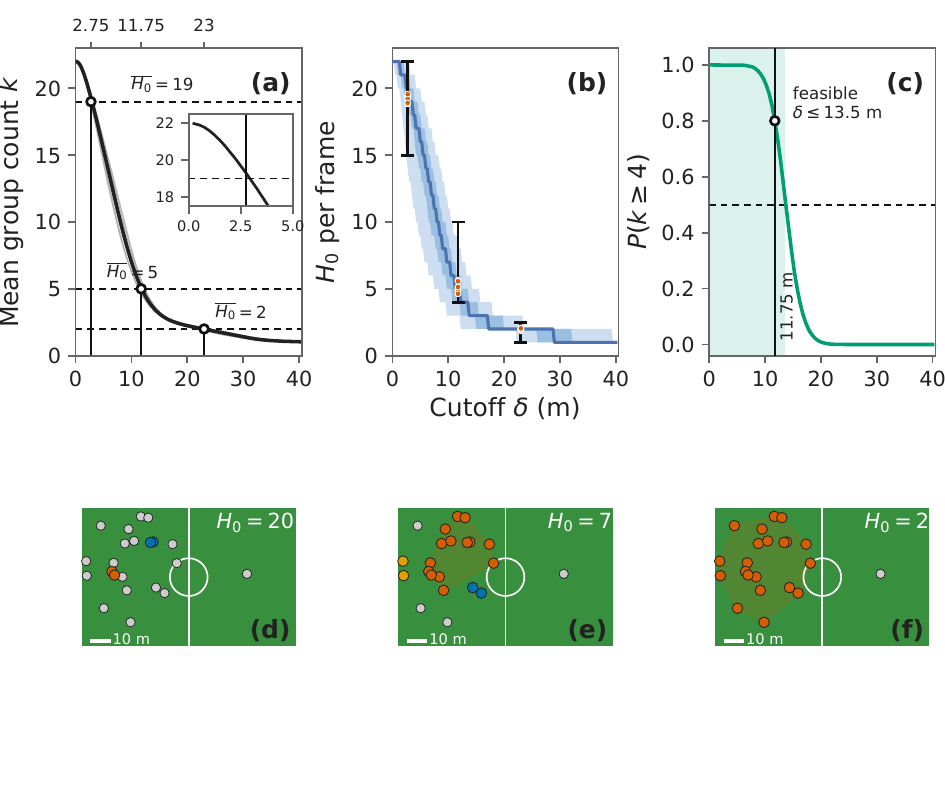}
\caption{Cutoff selection from the group-count curve. Sweep on all
complete frames of the ten SkillCorner matches (436{,}648 frames);
not the 150-frame sample \texorpdfstring{$\tilde{T}$}{} of
Section~\ref{sec:data}. Grid
\texorpdfstring{$\delta\in[0.25, 40.0]$}{}~m at $0.25$~m.
\textbf{(a)}~Pooled mean group-count curve
\texorpdfstring{$\overline{k}(\delta)$}{} (black) with the ten
per-match curves (grey). Targets are group counts:
\texorpdfstring{$\overline{k}=n-3=19$}{} (most agents resolved),
\texorpdfstring{$\overline{k}=5$}{} (a few coordinating groups;
a loop needs four vertices), and
\texorpdfstring{$\overline{k}=2$}{} (two spatial
envelopes; team labels withheld, agreement with sides not tested). Circles
mark the inversion at $2.75$, $11.75$, and $23.0$~m (top axis); the
inset zooms the individual rule.
\textbf{(b)}~Per-frame group-count \texorpdfstring{$k$}{} distribution (median,
interquartile band, and 5th--95th centile band). Vertical brackets are
the acceptance intervals \texorpdfstring{$[15,22]$}{},
\texorpdfstring{$[4,10]$}{}, and \texorpdfstring{$[1,2.5]$}{}; orange
dots are the ten per-match means, all inside. Frame-to-frame variance
is why the acceptance intervals, not a single per-frame count, define
the test.
\textbf{(c)}~Feasibility of the tactical rule.
\texorpdfstring{$k$}{} is the number of groups in a frame and
\texorpdfstring{$P(k\ge 4)$}{} the fraction of frames with at least
four; the adopted $11.75$~m sits at \texorpdfstring{$P=0.80$}{}, inside
the feasible region (\texorpdfstring{$\delta\le 13.5$}{}~m).
\textbf{(d--f)}~The same cutoffs on primary-match sample frame~95
(\texorpdfstring{$k=20,7,2$}{}; one frame, near the pooled targets
$19$, $5$, $2$). Coloured hulls are multi-player clusters, grey are
singletons; colours distinguish separate topological components in this
frame, not player teams. Each pitch carries a $10$~m scale bar.
Clustering-quality diagnostics are in Supplementary
Figure~\ref{fig:diagnostics} and are not the selector.}
\label{fig:cutoff}
\end{figure}

\subsection{Filtration extent on reduced clouds}
\label{sec:filtrationextent}

The Vietoris--Rips complex is computed in the usual way on
$\tilde{P}(\tilde{t})$. Each reduced cloud has at most 22 centroids,
so the full filtration is inexpensive and is run to the diameter: the
maximum pairwise distance between centroids. At that extent the
complex is a full simplex, so every $H_1$ class on this corpus is
finite.

Persistence diagrams are computed with Ripser via Ripser.py
\citep{bauer2021ripser}, with coefficients in $\mathbb{F}_2$. We report
finite $H_1$ bars. The Results use three summaries of those bars.
\emph{Presence} is the fraction of frames with at least one finite
$H_1$ bar. \emph{Filtration lifetime} $p$ is death minus birth: the
length of a bar, in metres on the Vietoris--Rips parameter.
\emph{Total persistence} is the sum of $p$ over the finite bars in a
frame. It is the Spearman input in
Section~\ref{sec:complementarity}. None of these summaries is a
duration in seconds, and the 150-frame subsample of
Section~\ref{sec:data} does not measure how long a loop lasts on the
clock. The $H_0$ counts reported in
Section~\ref{sec:scaleh0} are read from these diagrams at filtration
zero. We cross-checked all
primary-match diagrams against GUDHI \citep{gudhi2014} and giotto-tda
\citep{tauzin2021}. Birth--death pairs agreed to within numerical
tolerance ($10^{-6}$~m). GUDHI is also used for the bottleneck-distance
and landscape computations reported in
Section~\ref{sec:complementarity}.

\subsection{Closed cycle identification}
\label{sec:cycles}

Each finite $H_1$ bar is assigned the 1-cycle returned by column
reduction of the Vietoris--Rips boundary matrix over $\mathbb{F}_2$.
Because the filtration runs to the diameter, the complex contains
every edge and every triangle on the centroid cloud. The reduction
pairs the edge that creates the class with the triangle that destroys
it. The representative is the reduced boundary of that triangle. Every
edge of the cycle has length at most the birth value, and the longest
edge is the creating edge, so the cycle is present in the complex at
birth. A triangle cannot represent a bar
(Section~\ref{sec:cutoffselection}). On the primary match the
representative is a simple cycle for all 403 finite bars
(Section~\ref{sec:cyclegeometry}). Birth--death values from the
reduction match the Ripser diagrams to within $10^{-5}$~m; the looser
tolerance relative to the GUDHI check ($10^{-6}$~m) is stored
float32 precision in the Ripser diagrams.

\subsection{Statistical tests}
\label{sec:stats}

$H_1$ detection could reflect the number of centroids rather than
their arrangement. Each frame is therefore compared against a matched
null. For a frame whose clustering yields $k$ centroids, the null
holds $k$ fixed and draws $k$ points uniformly from the convex hull of
those same centroids. The null points therefore lie inside the
observed hull; the hull vertices are not kept. Only the arrangement is
randomised. The same filtration extent (cloud diameter) is used on
each null cloud. We use 200 null replicates per frame. The reported
statistic is the excess of observed over null $H_1$ presence, with
95\% confidence intervals from bootstrap resampling over matches.

Complementarity of the two $H_1$ levels
(Section~\ref{sec:complementarity}) is assessed by two frame-level
tests. The Spearman rank correlation is computed on total $H_1$
persistence: the sum of death minus birth over all finite $H_1$ bars in
a frame. The same correlation is also reported on loop counts, as a
robustness check. Fisher's exact test is computed on the binary
co-occurrence of $H_1$ presence at the two levels. Both statistics
carry 95\% confidence intervals obtained by bootstrap resampling over
matches (1{,}000 resamples), with the match as the resampling unit.
Bottleneck and landscape distances between the two levels' persistence
diagrams are computed using GUDHI, as described in
Section~\ref{sec:filtrationextent}.

The construct-validity check in Section~\ref{sec:eventcorr} uses a
two-sided Wilcoxon signed-rank test of $\Delta$ against zero.
Exact zeros are discarded before ranking (SciPy \texttt{zero\_method='wilcox'}).
For these sample sizes the $p$-value is SciPy's asymptotic approximation
(\texttt{method='auto'}, SciPy~1.13.1). The individual engagement and build-up classes have no exact zeros.
The tactical classes do, and those zeros are discarded before ranking.
The means include them.
Topology is evaluated on every tenth complete frame (1~Hz), not on
$\tilde{T}$. For each annotated event, $\Delta$ is the change in mean
total persistence from the five 1~Hz frames immediately before the
event to the five immediately after it. That window is five seconds
either side of the event; the event frame itself is excluded.
Event classes are pre-specified, and the $p$-values are nominal.

\subsection{Software and reproducibility}

All analyses were performed in Python~3.11. Persistence diagrams are
computed with Ripser.py~0.6.12 \citep{bauer2021ripser,tralie2018}.
Bottleneck distances and landscape representations use
GUDHI~3.11.0 \citep{gudhi2014}. giotto-tda~0.6.0 \citep{tauzin2021}
provided independent cross-checks. Supporting scientific Python packages
match the pinned \texttt{requirements.txt} accompanying the manuscript:
NumPy~2.0.2, SciPy~1.13.1, pandas~2.3.2, scikit-learn~1.6.1. Analysis
code, pipeline configuration, and pinned dependencies are included with
the manuscript materials. They will be released in a public repository
at arXiv posting (see Data Availability Statement).

\section{Results}

\subsection{Connected components (\texorpdfstring{$H_0$}{})}
\label{sec:scaleh0}

Addressing question~\ref{q:levels}, the uniform subsample reproduces
the three group-count levels of Section~\ref{sec:cutoffselection}.
At filtration zero, $H_0$ equals the group count $k$ by construction,
so the check is that the subsample matches the full-sweep counts.
Those levels are individual
($\delta = 2.75$~m), tactical ($\delta = 11.75$~m), and team
($\delta = 23.0$~m). Primary-match figures come from the uniform
150-frame sample of match 1996435 (Section~\ref{sec:data}).
Ten-match aggregates use the same sampling scheme (1{,}500 frames in
total).

At the individual level,
$k = 19.32 \pm 2.34$ (mean $\pm$ s.d.; range 10--22). At the tactical
level, $k = 5.04 \pm 1.69$ (range 2--10). At the
team level, the cloud usually collapses to one or
two groups: mean $1.96 \pm 0.36$. All 22 players lie in a single
group in 8.7\% of frames, split across two in 86.7\%, and across
three in 4.7\%.

The same three-level pattern holds in all ten matches. Grand means are
individual $k = 19.31 \pm 0.31$, tactical $k = 5.09 \pm 0.38$, and
team $k = 1.98 \pm 0.06$ (mean $\pm$ s.d.\ across matches).
Every match stays within the acceptance intervals of
Section~\ref{sec:cutoffselection}: the ten per-match means all fall
inside $[15,22]$, $[4,10]$, and $[1,2.5]$
(Figure~\ref{fig:cutoff}b). Figure~\ref{fig:cutoff} records the sweep
from which those cutoffs were taken. The pooled curve is asymmetric:
about $1.6$ groups merge per metre from the individual to the
tactical level, but only about $0.27$ per metre from the tactical to
the team level, so the two envelopes remain over a wide band
of $\delta$ (Figure~\ref{fig:cutoff}a). The spatial realisation on a
single frame (Figure~\ref{fig:cutoff}d--f) shows the same three
regimes: a mostly resolved set of agents at $2.75$~m, a handful of
coordinating groups at $11.75$~m, and two spatial envelopes at
$23.0$~m (topological components; agreement with the two sides was not
tested).

\subsection{\texorpdfstring{$H_1$}{} loop detection}
\label{sec:h1detection}

Addressing question~\ref{q:homology}, scale-attributable homology
detects loop structure at two of the three recovered levels. On
the primary match, the pipeline detects 403 $H_1$ loops across 150
uniformly sampled frames (Table~\ref{tab:h1single}). Loops at the
individual level are frequent. They appear in 144 of 150 frames
(96.0\%), at a mean rate of 2.52 per frame, with short filtration
lifetime ($\bar{p}=1.931 \pm 1.735$~m). Loops at the tactical level are
rarer: 23 frames (15.3\%), mean rate 0.17 per frame, with longer
filtration lifetime ($\bar{p}=3.778 \pm 2.723$~m, maximum 10.771~m).
Loops at the team level never occur ($H_1 = 0$ across all 1{,}500
frames in the ten-match sample).

Table~\ref{tab:h1single} collects these statistics in compact form.
$F$ denotes presence: the fraction of frames with at least one loop;
L/f, the mean loop count per frame; $\bar{p}$, mean filtration
lifetime (death minus birth over loops, in metres); and $p_{\max}$,
maximum filtration lifetime.

\begin{table}[h]
\centering
\caption{Single-match \texorpdfstring{$H_1$}{} statistics (primary match, 150 frames).
$\bar{p}$ is the mean of death minus birth over loops, in metres on the
Vietoris--Rips parameter, not a duration in time.}
\label{tab:h1single}
\begin{tabular}{@{}lccccr@{}}
\toprule
Level & Total & $F$ (\%) & L/f & $\bar{p}$ (m) & $p_{\max}$ (m) \\
\midrule
Individual (2.75~m) & 378 & 144/150 (96.0\%) & 2.52 & $1.931\pm1.735$ & 12.991 \\
Tactical (11.75~m)  & 25  & 23/150 (15.3\%)  & 0.17 & $3.778\pm2.723$ & 10.771 \\
Team (23.0~m)       & 0   & 0/150 (0\%)      & N/A  & N/A             & N/A \\
\bottomrule
\end{tabular}
\end{table}

\begin{remark}[Team-level $H_1$ needs four centroids]
\label{rem:teamnull}
A Vietoris--Rips complex needs at least four vertices to carry a
non-trivial 1-cycle. Three pairwise-connected vertices span a
2-simplex as soon as the last edge enters, so $k\le 3$ cannot carry a
loop. At $\delta = 23.0$~m the 436{,}648 complete frames split as
$k\le 2$ in 93.6\%, $k=3$ in 6.4\%, and $k=4$ in the remaining 141
frames (0.032\%). No frame has $k>4$. A loop is therefore impossible
on all but those 141 frames. On the 141 frames the computed $H_1$
count is zero, so team-level $H_1$ is absent on the whole sweep.
The 1{,}500-frame sample contains one of those $k=4$ frames, and that
frame has no loop either. Team-level loop structure on the typical
envelope would require a different representation (density fields or
Delaunay triangulations, for example).
\end{remark}

The two-level $H_1$ pattern extends to all ten matches (1{,}500
uniformly sampled frames; Table~\ref{tab:h1multi}). Individual-level
presence is $96.5\%\pm1.5\%$ (95\% CI $95.6$--$97.3\%$), between 94.7\%
and 98.7\% in every match. Tactical presence is $18.8\%\pm6.5\%$ (95\%
CI $15.2$--$22.7\%$), ranging from 11.3\% to 31.3\% across matches. The
primary match (15.3\% tactical) sits within one standard deviation of
the ten-match mean. The match was chosen for broadcast quality and
event annotation, not for its tactical $H_1$ rate.
Conditional mean filtration lifetime on the ten-match sample is
$1.886$~m at the individual level and $3.411$~m at the tactical level,
the same ordering as Table~\ref{tab:h1single}.

\begin{table}[h]
\centering
\caption{Multi-match \texorpdfstring{$H_1$}{} statistics (10 matches).
Presence = mean \texorpdfstring{$\pm$}{} s.d.\ across matches; 95\%
bootstrap CIs from 1{,}000 resamples over matches.
$\bar{p}$ is mean filtration lifetime over loops
(\texorpdfstring{$\sum p / \sum H_1$}{}), not the per-frame average
that includes zeros. The s.d.\ column is the standard deviation of the
ten per-match conditional means.}
\label{tab:h1multi}
\begin{tabular}{@{}lccccr@{}}
\toprule
Level & Total & Presence (\%) & 95\% CI & $\bar{p}$ (m) & s.d. \\
\midrule
Individual & 4{,}039 & $96.5\%\pm1.5\%$ & $95.6$--$97.3\%$ & 1.886 & 0.145 \\
Tactical   & 306     & $18.8\%\pm6.5\%$ & $15.2$--$22.7\%$ & 3.411 & 0.419 \\
Team       & 0       & $0.0\%\pm0.0\%$  & N/A              & N/A   & N/A \\
\bottomrule
\end{tabular}
\end{table}

Presence alone cannot separate arrangement from group count, because
more centroids close more cycles. The matched null of
Section~\ref{sec:stats} holds $k$ fixed and draws points uniformly
inside the observed convex hull (hull vertices are not kept), so only
the arrangement is randomised. Against that null,
tactical presence is 18.8\% compared with 9.1\%, an excess of $+9.7$
percentage points (Table~\ref{tab:null}). Table~\ref{tab:nullk} shows
where the excess arises. No loops appear in the 40.6\% of frames with
four or fewer tactical groups. Presence then rises from 9.3\% at
$k=5$ to 67.0\% at $k=8$ and stays above the null at every such $k$.
At the individual level the null rate is already 91.4\%, since about
twenty centroids in a bounded region almost always close a cycle, so
the observed excess is modest ($+5.1$ percentage points).

\begin{table}[h]
\centering
\caption{\texorpdfstring{$H_1$}{} presence against a group-count- and hull-matched null (10 matches, 1{,}500 frames, 200 null replicates per frame). Excess is in percentage points, with 95\% bootstrap CIs over matches.}
\label{tab:null}
\begin{tabular}{@{}lcccc@{}}
\toprule
Level & Observed & Null & Excess & 95\% CI \\
\midrule
Individual & 96.5\% & 91.4\% & $+5.1$ & $[+3.9, +6.1]$ \\
Tactical   & 18.8\% & 9.1\%  & $+9.7$ & $[+7.3, +12.2]$ \\
\bottomrule
\end{tabular}
\end{table}

\begin{table}[h]
\centering
\caption{Tactical-level \texorpdfstring{$H_1$}{} presence by group count \texorpdfstring{$k$}{}, against the matched null of Table~\ref{tab:null} (10 matches, 1{,}500 frames).}
\label{tab:nullk}
\begin{tabular}{@{}rcccc@{}}
\toprule
$k$ & Frames & Observed & Null & Excess \\
\midrule
$\le 4$ & 609 & $0.0\%$ & $0.4\%$ & $-0.4$ \\
5 & 344 & $9.3\%$ & $4.1\%$ & $+5.2$ \\
6 & 252 & $26.6\%$ & $12.0\%$ & $+14.5$ \\
7 & 149 & $51.0\%$ & $21.7\%$ & $+29.3$ \\
8 & 94 & $67.0\%$ & $33.4\%$ & $+33.6$ \\
$\ge 9$ & 52 & $84.6\%$ & $49.0\%$ & $+35.6$ \\
\bottomrule
\end{tabular}
\end{table}

\subsection{Closed cycle structures}
\label{sec:cyclegeometry}

\begin{figure}[tp]
\centering
\includegraphics[width=\textwidth,keepaspectratio]{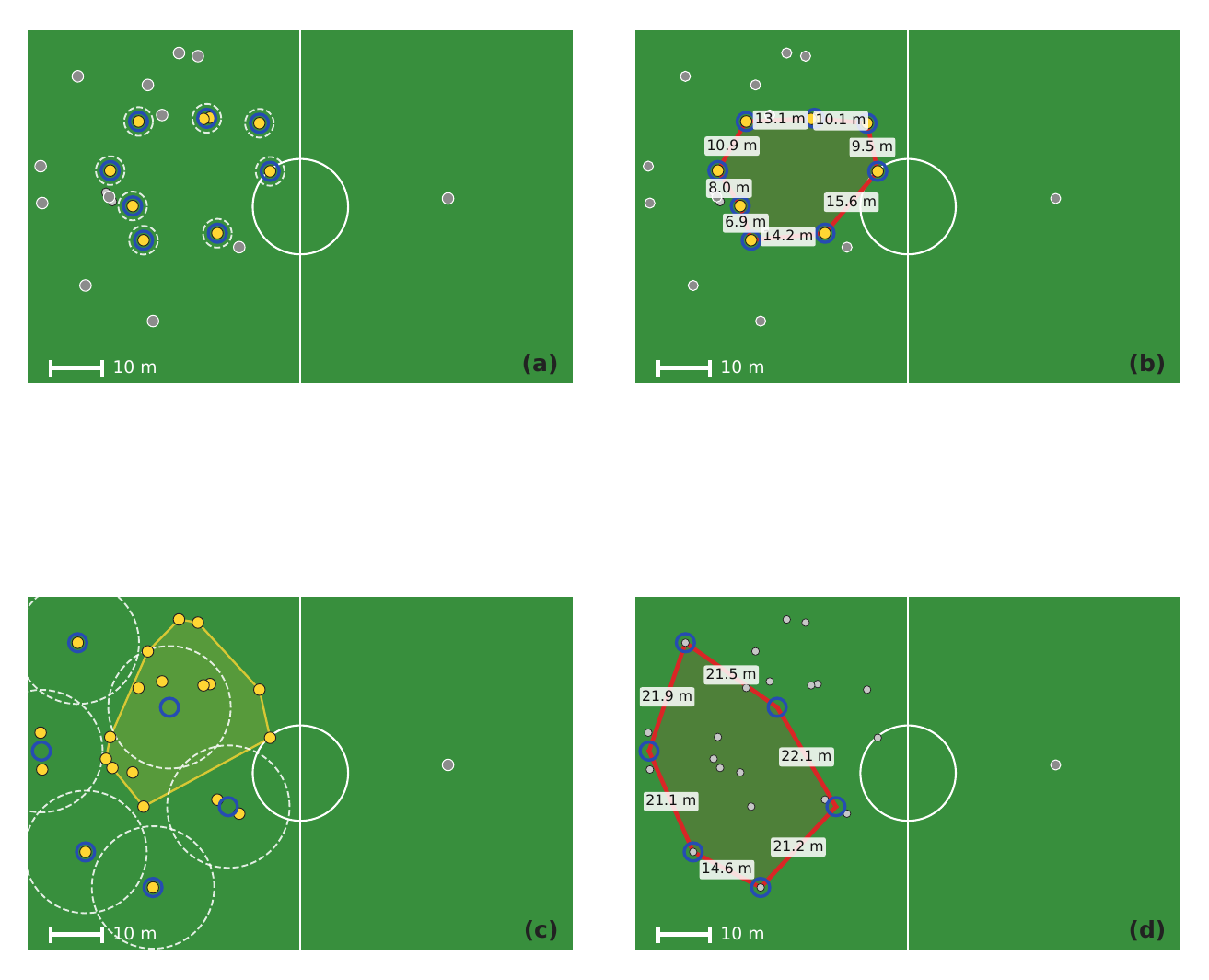}
\caption{Cutoff versus filtration on one sample frame of SkillCorner
match 1996435 (sample frame~95). Left: vertex set after clustering at
\texorpdfstring{$\delta$}{}. Gold markers belong to this row's cycle
clusters; the hull in (c) is the 14-player single-linkage cluster;
dashed circles have radius \texorpdfstring{$\delta$}{} on the cycle
vertices only. Right: \texorpdfstring{$H_1$}{} representative of
largest \texorpdfstring{$p$}{} on those vertices
(\texorpdfstring{$p=6.540$}{}~m and
\texorpdfstring{$p=9.942$}{}~m). Cycle edges are filtration
distances (\texorpdfstring{$6.9$--$15.6$}{}~m in (b);
\texorpdfstring{$14.6$--$22.1$}{}~m in (d)). The longest edge is the
birth value. Panel (d) draws centroids, not the absorbed players.
These are the longest bars on frame~95, not the longest on the match;
the cycles have eight vertices in (b) and six in (d).
A 10~m scale bar is shown on each panel. Uniform sample,
\texorpdfstring{$n=150$}{} frames, every 290th complete frame (the
same rule as the ten-match analysis).}
\label{fig:cycles}
\end{figure}

\begin{figure}[tp]
\centering
\includegraphics[width=\textwidth,keepaspectratio]{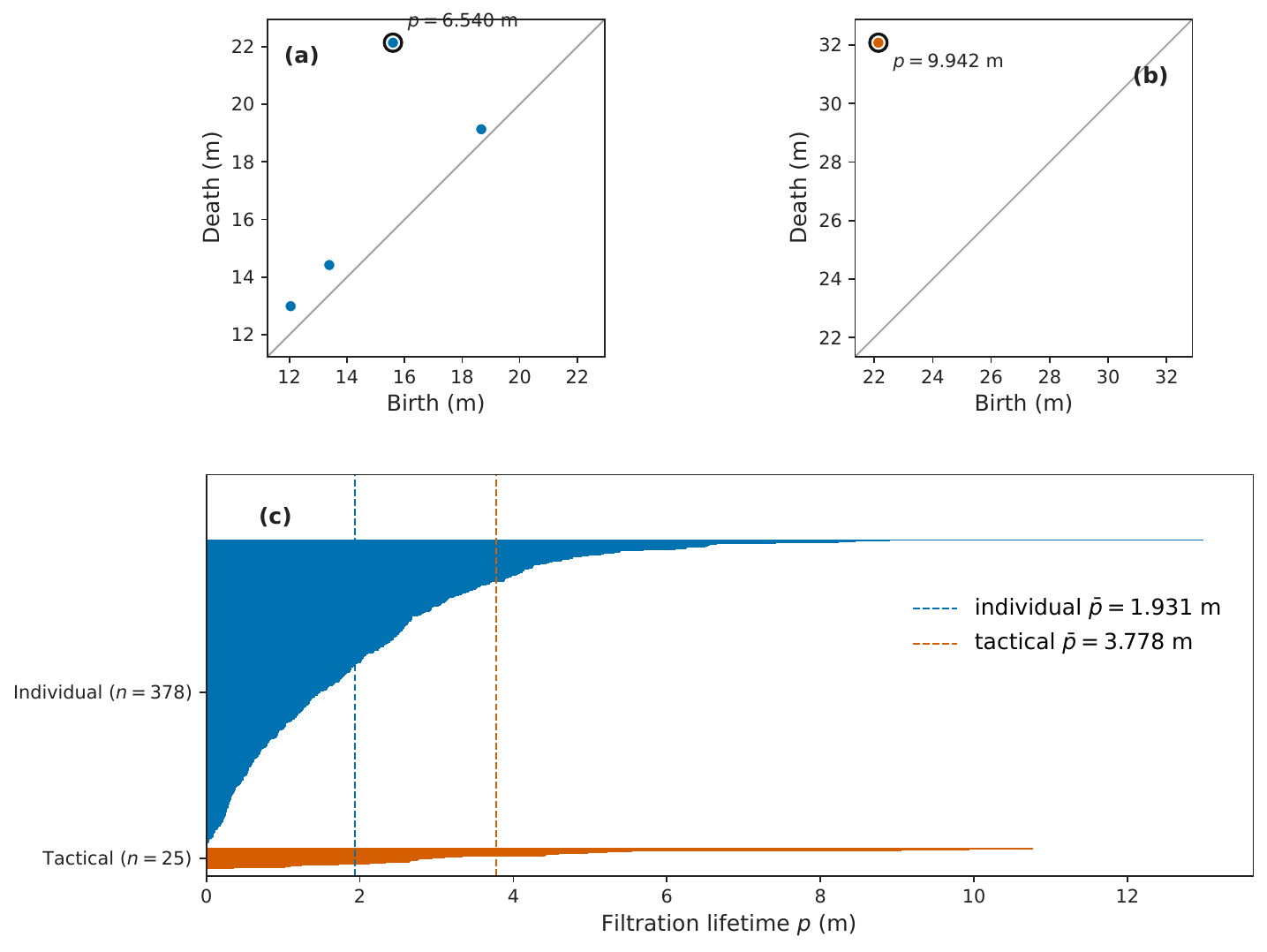}
\caption{Finite \texorpdfstring{$H_1$}{} bars at two organisational
levels on the primary match (uniform 150-frame sample).
\textbf{(a)}~Individual and \textbf{(b)}~tactical persistence diagrams
for sample frame~95, the same frame as Figure~\ref{fig:cycles}.
The marked pair is the bar of largest \texorpdfstring{$p$}{} on that frame
(\texorpdfstring{$p=6.540$}{}~m and
\texorpdfstring{$p=9.942$}{}~m), whose geometric representative appears
in Figure~\ref{fig:cycles}.
\textbf{(c)}~Every finite bar on the primary match, one track per
organisational level (378 individual, 25 tactical).
The dashed ticks are Table~\ref{tab:h1single}'s $\bar{p}$: the mean of
these bar lengths.
The two levels are not superimposed: that would recreate the mixing of
Section~\ref{sec:scaleconflation}.
The individual-level bar of largest \texorpdfstring{$p$}{} in
Table~\ref{tab:h1single} (frame~141) is a near-collinear sliver and is
not the cycle shown in Figure~\ref{fig:cycles}.}
\label{fig:h1bars}
\end{figure}

All 403 primary-match $H_1$ bars have a simple-cycle representative
from the reduction in Section~\ref{sec:cycles}. The cycle is present
at birth by construction: its longest edge is the birth value. The cycles have four
to thirteen vertices, and 352 of the 403 have four, five, or six.
Figure~\ref{fig:cycles} shows sample frame~95 at both levels. The left
column is the vertex set after clustering. The right column is the
representative of largest $p$ on that set.
At $\delta=2.75$~m the cycle has eight vertices, seven of them
singleton clusters and one a pair, and the edges run from $6.9$ to
$15.6$~m (\texorpdfstring{$p=6.540$}{}~m).
At $\delta=11.75$~m the cycle has six groups, one a $14$-player
single-linkage cluster, and the edges run from $14.6$ to $22.1$~m
(\texorpdfstring{$p=9.942$}{}~m).
The two cycles are not the same bar: they use different vertices and
are born at $15.6$~m and $22.1$~m.
Figure~\ref{fig:h1bars} shows those bars on the persistence diagram,
together with every finite $H_1$ bar on the primary match.
The bars of largest $p$ in Table~\ref{tab:h1single} are not used for
the figure: the individual-level bar of largest $p$ (frame~141) is a
near-collinear sliver.

\subsection{Sensitivity analysis}
\label{sec:sensitivity}

Detection is not confined to the adopted cutoff. Tactical $H_1$ counts fall monotonically
as the cutoff widens. On the
primary match's 150 frames, sweeping $\delta\in[6,16]$~m gives 275
loops (87.3\% of frames) at $\delta=6$~m and none at $\delta=16$~m.
The operative range is $[6,14]$~m (Table~\ref{tab:sensitivity}). The
adopted cutoff $\delta=11.75$~m lies at the conservative end of that
range (15.3\% frame presence).

\begin{table}[h]
\centering
\caption{Tactical-level cutoff sensitivity (150 frames, primary match).}
\label{tab:sensitivity}
\begin{tabular}{@{}lccc@{}}
\toprule
$\delta$ (m) & Total $H_1$ & Frame presence & Mean $k$ \\
\midrule
6  & 275 & 87.3\% & 13.4 \\
8  & 162 & 68.0\% & 9.8 \\
10 & 78  & 42.7\% & 7.0 \\
11.75 & 25 & 15.3\% & 5.0 \\
12 & 21  & 12.7\% & 4.8 \\
14 & 5   & 3.3\%  & 3.5 \\
16 & 0   & 0.0\%  & 2.8 \\
\bottomrule
\end{tabular}
\end{table}

\subsection{Complementarity of the two \texorpdfstring{$H_1$}{} levels}
\label{sec:complementarity}

Addressing question~\ref{q:distinct}, the two $H_1$ levels carry
distinct rather than redundant information.
Over 1{,}500 uniformly sampled frames, total individual and tactical
$H_1$ persistence correlate weakly (Spearman $\rho=0.234$, $p<0.001$;
95\% bootstrap CI $[0.181, 0.276]$). The same holds for loop counts
($\rho=0.205$, $p<0.001$). The finding does not depend on whether the
comparison uses total persistence or loop counts.

Co-occurrence exceeds chance (Fisher odds ratio 6.12, $p=0.002$;
bootstrap CI $[2.32, 16.33]$), but the association is one-sided
(Table~\ref{tab:fisher}). In 1{,}167 frames an individual loop appears
without a tactical partner. In only two frames does the reverse occur.
Because individual loops are present in almost every frame, joint
presence is expected once a tactical loop forms, and it does not imply
that the two levels record the same structure. The weak rank
correlation therefore remains the main evidence for complementarity.

\begin{table}[h]
\centering
\caption{Frame counts of \texorpdfstring{$H_1$}{} presence at the two levels (1{,}500 frames).}
\label{tab:fisher}
\begin{tabular}{@{}lcc@{}}
\toprule
 & Tactical $H_1$ present & Tactical $H_1$ absent \\
\midrule
Individual $H_1$ present & 280 & 1{,}167 \\
Individual $H_1$ absent  & 2   & 51 \\
\bottomrule
\end{tabular}
\end{table}

Bottleneck distance between the two levels'
diagrams has median 1.456~m and 95th percentile 3.556~m. The
95th percentile is close to the ten-match tactical mean bar length,
3.411~m (Table~\ref{tab:h1multi}). Landscape $L^2$ distance has median 5.477.
The levels differ by roughly as much as their features are large, not
by a small perturbation of one shared pattern.

\subsection{Event correlation}
\label{sec:eventcorr}

Addressing question~\ref{q:validity}, total persistence moves with
on-ball events. The comparison is a construct-validity check against
measurement noise. It uses 103{,}856 SkillCorner event--topology pairs
from the ten matches.

For each event, $\Delta$ is the change in mean total persistence from
the five 1~Hz frames before the event to the five after it
(Section~\ref{sec:stats}). At the individual level, an on-ball
engagement is followed by a drop. The mean change is
$\Delta=-0.253$~m ($n=8{,}927$, Wilcoxon signed-rank $p<10^{-13}$).
Build-up is followed by a rise. The mean change is
$\Delta=+0.700$~m ($n=618$, Wilcoxon signed-rank $p<10^{-7}$). At the tactical level the mean changes are
$\Delta=-0.056$~m for engagement ($n=8{,}927$, of which $3{,}738$ are
exact zeros; Wilcoxon signed-rank $p=0.013$ on the remainder) and
$\Delta=+0.339$~m for build-up ($n=618$, of which $153$ are exact
zeros; $p<10^{-5}$).

The event classes were specified in advance, and the $p$-values are
nominal. Multiple-testing control and a football reading of these
shifts belong to a companion manuscript.

\section{Discussion}

\subsection{Recovered organisational levels}
\label{sec:disc-levels}

The three $H_0$ regimes
(individual, tactical, and team) are the named group-count targets of
Section~\ref{sec:cutoffselection}, read from the pooled group-count
curve on every complete frame of the
ten matches (Figure~\ref{fig:cutoff}). Those regimes remain over a
range of $\delta$ rather than appearing only at the adopted cutoffs.
The metre values are specific to this corpus. Another domain still
requires the interaction lengths to be re-derived.

The tactical distance is the point on that curve where the mean group
count lies nearest five, and where frames with at least four groups
are still common (Figure~\ref{fig:cutoff}c). On the 1~Hz diagnostic
subset, the silhouette score has one interior local maximum, at
$7.0$~m. That distance is a small-group alternative. Once frames that
have collapsed to a single group are omitted, the score rises again
through the two-envelope regime (Supplementary
Figure~\ref{fig:diagnostics}). We record that curve and keep the
group-count cutoff.

\subsection{Two \texorpdfstring{$H_1$}{} regimes}
\label{sec:disc-homology}

Scale-attributable homology
detects loops at two of the three recovered levels. Individual-level
loops are frequent, and tactical-level loops are rarer, with longer
filtration lifetime (Tables~\ref{tab:h1single}--\ref{tab:h1multi};
Figure~\ref{fig:h1bars}). The 150-frame subsample does not resolve
formation or dispersion of loops between samples
(Section~\ref{sec:data}).

On the primary match, every finite $H_1$ bar has a simple-cycle
representative, present at birth by construction
(Figure~\ref{fig:cycles}). Detection is not confined to the adopted
cutoff (Section~\ref{sec:sensitivity}). Tactical $H_1$ is detected on the
band $[6,14]$~m, not only at an isolated optimum.

The pipeline therefore reports three $H_0$ regimes and two $H_1$
regimes. A team-level loop needs four centroids. Four centroids occur in
141 of 436{,}648 frames, and none of those frames has a loop
(Remark~\ref{rem:teamnull}). Recovering
team-level loop structure on the typical envelope would require a
different representation, such as spatial density fields or Delaunay
triangulations. Linkage choice changes tactical $H_1$ counts by nearly
an order of magnitude; that caveat is taken up in
Section~\ref{sec:limitations}.

\subsection{Distinct structure at two levels}
\label{sec:disc-distinct}

The two $H_1$ levels carry distinct rather than redundant
information (Section~\ref{sec:complementarity}): Spearman
$\rho=0.234$ on total persistence, one-sided co-occurrence
(Table~\ref{tab:fisher}), and bottleneck distance on the order of
the tactical mean bar. These statistics do not test whether the
tactical diagram is a coarsening of the individual diagram.

\subsection{Construct validity}
\label{sec:disc-validity}

Total persistence moves with on-ball events
(Section~\ref{sec:eventcorr}). At the individual level, an engagement
is followed by a mean drop of $0.253$~m, and build-up by a mean rise
of $0.700$~m. At the tactical level, both classes move in the same
directions as at the individual level. This is a construct-validity check against measurement
noise. Multiple-testing control and a football reading of the shifts
belong to a companion manuscript.

\subsection{Limitations}
\label{sec:limitations}

Linkage selection is a substantive methodological choice for the
composed map (cluster at $\delta$, then Vietoris--Rips on centroids).
Across a 600-frame, four-match comparison sample, single linkage
detects 106 tactical-level $H_1$ loops. Complete linkage detects 802.
Ward's method detects 822. The difference is almost an order of
magnitude. Point-cloud stability theorems do not bound this map when
single-linkage merges jump; characterising diagram stability under
clustering is an open problem we defer to follow-on work. The gap is
large enough to change which scientific picture the data support, not
merely the precision of one estimate. We retain single linkage because
its definition is the most direct reading of spatial proximity. Its
tendency to chain is a likely source of the gap with complete linkage
and Ward's method; resolving that gap is left open.

A more principled selection criterion would come from the dynamical
system itself, rather than from clustering-quality metrics alone. One
candidate is the linkage under which a governing equation for a
persistence functional admits the sparsest representation, in the
sense of sparse identification of nonlinear dynamics. The functional
would be the landscape $L^2$ norm or the tactical $H_1$
total-persistence sequence. Operationalising this would require a
choice of dynamical state, a defence of the recovered library against
the Akaike information criterion (AIC), the Bayesian information
criterion (BIC), or cross-validation, and a check that the persistence
sequence is lower-dimensional under the selected linkage. We defer this
to the forthcoming full-season work. A population-sized sample of
match sequences is what makes the sparsity comparison meaningful.

A landscape-path stability criterion (minimise variation of the
persistence landscape under small perturbations of $\delta$) remains a
future estimator of the tactical cutoff. It is computable with the
landscape infrastructure of Section~\ref{sec:complementarity}. We
defer it to the persistence-landscape companion work.
Section~\ref{sec:sensitivity} reports the $[6,14]$~m tactical
$H_1$ band as an empirical property around the adopted $11.75$~m.

All data analysed here are broadcast-derived tracking at 10~Hz.
Broadcast tracking typically offers lower spatial precision than
higher-frequency optical systems. That may affect the magnitude of
filtration lifetimes reported. The structural findings (the three
$H_0$ regimes, the $H_1$ presence rates, and the sensitivity profiles)
depend on relative rather than absolute spatial precision. We expect,
but have not tested, that they are robust across tracking technologies.
A direct comparison of filtration lifetimes against optical tracking
data remains for future work.

\subsection{Outlook}

Two extensions are in progress. The ten-match evidence base is being scaled
to a full season of Championship matches. The season will characterise
population-level distributions of $H_0$ and $H_1$ counts, filtration
lifetimes, and landscape norms, and will test whether matches carry a
stable tactical signature at population scale. It is also the sample
on which the linkage criterion above can be evaluated, because a sparse
governing equation for a persistence functional needs a population of
match sequences. Separately, persistence landscape dynamics are being
developed so that each match is a path through landscape space. That
representation is the setting in which the landscape-stability cutoff
can be evaluated, with the match-level landscape, not the per-frame
summary, as the resampling unit.

\section{Conclusion}

By construction, each diagram is computed on the centroids of one
organisational level. On this corpus the named group-count targets
are met at $2.75$~m, $11.75$~m, and $23.0$~m, and all ten match
means lie in the acceptance bands. On the primary match, every
finite $H_1$ bar has a simple-cycle representative, present at birth
by construction. Tactical loops exceed the group-count-matched null
of Section~\ref{sec:stats} by $9.7$ percentage points
(Section~\ref{sec:h1detection}). The two loop-bearing levels are
associated at Spearman $\rho=0.234$, co-occur one-sidedly, and have
bottleneck distance on the order of the tactical mean bar
(Section~\ref{sec:complementarity}). Football was the measurement
setting. Applying the pipeline to another bounded competitive system
requires re-deriving the interaction lengths, which is not tested
here.

\section*{Declarations}

\subsection*{Competing Interests}
The authors have no competing interests to declare.

\subsection*{Acknowledgements}
The authors thank SkillCorner for use of the open broadcast tracking
dataset.

\subsection*{Funding}
This research received no specific grant from any funding agency in the
public, commercial, or not-for-profit sectors; it was conceived and
conducted independently by the authors.

\subsection*{Data Availability Statement}
Positional tracking data were provided by SkillCorner under an open-data
licence (\url{https://github.com/SkillCorner/opendata}). Analysis code,
pipeline configuration, pinned \texttt{requirements.txt}, and the result
files used for the figures and tables in this paper are included with
the manuscript materials and will be released in a dedicated public
repository at arXiv posting, deposited in the Swansea University Zenodo community.

\setcounter{figure}{0}
\setcounter{table}{0}
\renewcommand{\thefigure}{S\arabic{figure}}
\renewcommand{\thetable}{S\arabic{table}}
\renewcommand{\theHfigure}{S\arabic{figure}}
\renewcommand{\theHtable}{S\arabic{table}}

\section*{Supplementary note: temporal autocorrelation}
\label{sec:acf}

Headline $H_0$ and $H_1$ tables use the uniform 150-frame rule of
Section~\ref{sec:data}. Supplementary Figure~\ref{fig:acf} is a
diagnostic on the primary match at 1~Hz; it does not choose the stride.
Generate with \texttt{pipeline/steps/09\_acf\_supplement.py}.

\IfFileExists{figures/figS1_acf.pdf}{%
\begin{figure}[h]
\centering
\includegraphics[width=0.85\textwidth]{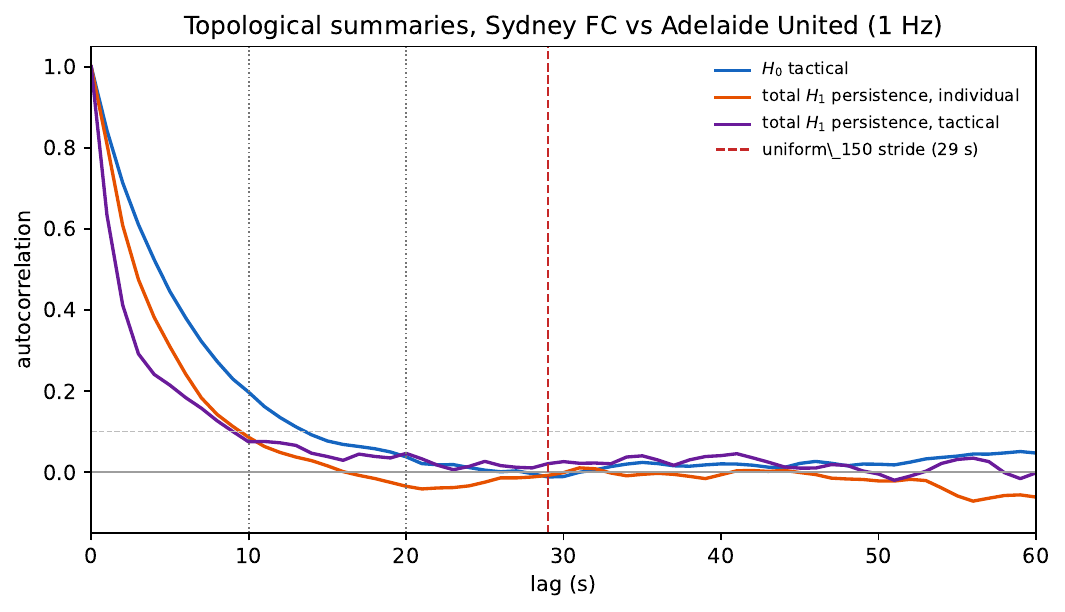}
\caption{Autocorrelation of frame-level topological summaries on
SkillCorner match 1996435 at 1~Hz. Series: tactical
\texorpdfstring{$H_0$}{}, and total \texorpdfstring{$H_1$}{}
persistence at the individual and tactical levels. The dashed red line
is the uniform-150 stride.}
\label{fig:acf}
\end{figure}
}{%
\par\textit{Supplementary Figure~S1 is not yet generated. Run
\texttt{09\_acf\_supplement.py} once SkillCorner open data are available.}
\label{fig:acf}
}

\section*{Supplementary note: clustering-quality diagnostics}
\label{sec:diagnostics}

The cutoffs in Figure~\ref{fig:cutoff} are read from the group-count
curve, not from a clustering-quality score. For completeness we
record three standard diagnostics on a deterministic 1~Hz subset
(every 10th complete frame): the Calinski--Harabasz index, the mean
silhouette score, and the Shannon entropy of cluster sizes
(information-content). Silhouette is undefined when a frame collapses
to a single cluster ($k=1$); those frames are omitted rather than
coded as 0. None of these curves selects the adopted cutoffs.

The silhouette rises again beyond the tactical level. This is an
artefact of the shrinking $k\ge 2$ subsample: as $\delta$ grows, only
frames that still hold two or more widely separated envelopes
contribute, and such configurations are trivially well separated. The
only interior silhouette local maximum is at $7.0$~m, a small-group
alternative that we report but do not adopt.

\IfFileExists{figures/figS2_cutoff_diagnostics.pdf}{%
\begin{figure}[h]
\centering
\includegraphics[width=0.62\textwidth]{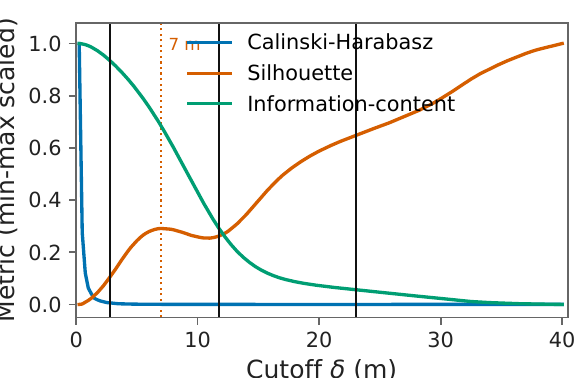}
\caption{Clustering-quality diagnostics on the 1~Hz subset, each
min-max scaled to \texorpdfstring{$[0,1]$}{} for display: the
Calinski--Harabasz index, the mean silhouette score, and
information-content. Solid vertical lines mark the adopted cutoffs
($2.75$, $11.75$, $23.0$~m); the dotted line marks the interior
silhouette local maximum ($7.0$~m). The silhouette rise at large
\texorpdfstring{$\delta$}{} reflects the shrinking
\texorpdfstring{$k\ge 2$}{} subsample, not a better partition. These
quality metrics are diagnostics, not the selector.}
\label{fig:diagnostics}
\end{figure}
}{%
\par\textit{Supplementary Figure~S2 is not yet generated. Run
\texttt{pipeline/steps/10\_cutoff\_sweep\_figure.py} once the
diagnostics subset has been written.}
\label{fig:diagnostics}
}

\section*{Supplementary note: SkillCorner match identifiers}

Ten A-League matches from the SkillCorner open repository. Home and
away names are those recorded in the tracking files. The primary match
is used for single-match $H_1$ tables, cycle geometry, and
Figure~\ref{fig:acf}.

\begin{table}[h]
\centering
\caption{SkillCorner match identifiers.}
\label{tab:matches}
\begin{tabular}{@{}llll@{}}
\toprule
SkillCorner ID & Home & Away & Role \\
\midrule
1886347 & Auckland FC & Newcastle & multi-match \\
1899585 & Auckland FC & Wellington P FC & multi-match \\
1925299 & Brisbane FC & Perth Glory & multi-match \\
1953632 & CC Mariners & Melbourne City & multi-match \\
1996435 & Sydney FC & Adelaide United & primary \\
2006229 & Melbourne City & Macarthur FC & multi-match \\
2011166 & Wellington P FC & Melbourne V FC & multi-match \\
2013725 & Western United & Sydney FC & multi-match \\
2015213 & Western United & Auckland FC & multi-match \\
2017461 & Melbourne V FC & Auckland FC & multi-match \\
\bottomrule
\end{tabular}
\end{table}

\FloatBarrier
\bibliographystyle{unsrtnat}
\bibliography{references}

@preamble{ "\providecommand{\noopsort}[1]{} " }

@article{carlsson2009,
  author    = {Carlsson, Gunnar},
  title     = {Topology and data},
  journal   = {Bulletin of the American Mathematical Society},
  year      = {2009},
  volume    = {46},
  number    = {2},
  pages     = {255--308},
  doi       = {10.1090/S0273-0979-09-01249-X}
}

@book{edelsbrunner2010,
  author    = {Edelsbrunner, Herbert and Harer, John},
  title     = {Computational Topology: An Introduction},
  publisher = {American Mathematical Society},
  address   = {Providence, {RI}},
  year      = {2010}
}

@article{ghrist2008,
  author    = {Ghrist, Robert},
  title     = {Barcodes: the persistent topology of data},
  journal   = {Bulletin of the American Mathematical Society},
  year      = {2008},
  volume    = {45},
  number    = {1},
  pages     = {61--75},
  doi       = {10.1090/S0273-0979-07-01191-3}
}

@article{munch2017,
  author    = {Munch, Elizabeth},
  title     = {A user's guide to topological data analysis},
  journal   = {Journal of Learning Analytics},
  year      = {2017},
  volume    = {4},
  number    = {2},
  pages     = {47--61},
  doi       = {10.18608/jla.2017.42.6}
}

@article{chazal2021,
  author    = {Chazal, Fr{\'e}d{\'e}ric and Michel, Bertrand},
  title     = {An introduction to topological data analysis:
               fundamental and practical aspects for data scientists},
  journal   = {Frontiers in Artificial Intelligence},
  year      = {2021},
  volume    = {4},
  pages     = {667963},
  doi       = {10.3389/frai.2021.667963}
}

@article{xia2014,
  author    = {Xia, Kelin and Wei, Guo-Wei},
  title     = {Persistent homology analysis of protein structure,
               flexibility and folding},
  journal   = {International Journal for Numerical Methods in
               Biomedical Engineering},
  year      = {2014},
  volume    = {30},
  number    = {8},
  pages     = {814--844},
  doi       = {10.1002/cnm.2655}
}

@article{hiraoka2016,
  author    = {Hiraoka, Yasuaki and Nakamura, Takenobu
               and Hirata, Akio and Escolar, Emerson G.
               and Matsue, Kaname and Nishiura, Yasumasa},
  title     = {Hierarchical structures of amorphous solids
               characterized by persistent homology},
  journal   = {Proceedings of the National Academy of Sciences},
  year      = {2016},
  volume    = {113},
  number    = {26},
  pages     = {7035--7040},
  doi       = {10.1073/pnas.1520877113}
}

@article{edelsbrunner2002,
  author    = {Edelsbrunner, Herbert and Letscher, David
               and Zomorodian, Afra},
  title     = {Topological persistence and simplification},
  journal   = {Discrete \& Computational Geometry},
  year      = {2002},
  volume    = {28},
  number    = {4},
  pages     = {511--533},
  doi       = {10.1007/s00454-002-2885-2}
}

@article{cohensteiner2007,
  author    = {Cohen-Steiner, David and Edelsbrunner, Herbert
               and Harer, John},
  title     = {Stability of persistence diagrams},
  journal   = {Discrete \& Computational Geometry},
  year      = {2007},
  volume    = {37},
  number    = {1},
  pages     = {103--120},
  doi       = {10.1007/s00454-006-1276-5}
}

@article{bubenik2015,
  author    = {Bubenik, Peter},
  title     = {Statistical topological data analysis using
               persistence landscapes},
  journal   = {Journal of Machine Learning Research},
  year      = {2015},
  volume    = {16},
  number    = {1},
  pages     = {77--102}
}

@article{bauer2021ripser,
  author    = {Bauer, Ulrich},
  title     = {Ripser: efficient computation of {Vietoris--Rips}
               persistence barcodes},
  journal   = {Journal of Applied and Computational Topology},
  year      = {2021},
  volume    = {5},
  number    = {3},
  pages     = {391--423},
  doi       = {10.1007/s41468-021-00071-5}
}

@article{tralie2018,
  author    = {Tralie, Christopher and Saul, Nathaniel and Bar-On, Rann},
  title     = {{Ripser.py}: A lean persistent homology library for {Python}},
  journal   = {Journal of Open Source Software},
  year      = {2018},
  volume    = {3},
  number    = {29},
  pages     = {925},
  doi       = {10.21105/joss.00925}
}

@misc{gudhi2014,
  author       = {{The GUDHI Project}},
  title        = {{GUDHI} User and Reference Manual},
  year         = {2024},
  howpublished = {\url{https://gudhi.inria.fr/}},
  note         = {Version 3.11.0}
}

@article{tauzin2021,
  author    = {Tauzin, Guillaume and Lupo, Umberto and Tunstall, Lewis
               and P{\'e}rez, Julian Burella and Caorsi, Matteo
               and Medina-Mardones, Anibal M. and Dassatti, Alberto
               and Hess, Kathryn},
  title     = {giotto-tda: A topological data analysis toolkit
               for machine learning and data exploration},
  journal   = {Journal of Machine Learning Research},
  year      = {2021},
  volume    = {22},
  number    = {39},
  pages     = {1--6}
}

@article{topaz2015,
  author    = {Topaz, Chad M. and Ziegelmeier, Lori
               and Halverson, Tom},
  title     = {Topological data analysis of biological
               aggregation models},
  journal   = {PLoS ONE},
  year      = {2015},
  volume    = {10},
  number    = {5},
  pages     = {e0126383},
  doi       = {10.1371/journal.pone.0126383}
}

@article{gu2022,
  author    = {Gu, Kedi and Yan, Liang and Li, Xiang
               and Duan, Xiaojun and Liang, Jiye},
  title     = {Change point detection in multi-agent systems
               based on higher-order features},
  journal   = {Chaos},
  year      = {2022},
  volume    = {32},
  number    = {11},
  pages     = {113117},
  doi       = {10.1063/5.0100230}
}

@article{carlsson2010clustering,
  author  = {Carlsson, Gunnar and M{\'e}moli, Facundo},
  title   = {Characterization, stability and convergence of
             hierarchical clustering methods},
  journal = {Journal of Machine Learning Research},
  year    = {2010},
  volume  = {11},
  pages   = {1425--1470}
}

@incollection{botnan2022,
  author    = {Botnan, Magnus Bakke and Lesnick, Michael},
  title     = {An introduction to multiparameter persistence},
  booktitle = {Representations of Algebras and Related Structures},
  publisher = {EMS Press},
  address   = {Berlin},
  year      = {2023},
  pages     = {77--150},
  note      = {arXiv:2203.14289}
}

@misc{schindler2023,
  author       = {Schindler, Juni and Barahona, Mauricio},
  title        = {Analysing multiscale clusterings with persistent
                  homology},
  year         = {2023},
  eprinttype   = {arXiv},
  eprint       = {2305.04281},
  doi          = {10.48550/arXiv.2305.04281}
}

@article{sumpter2006,
  author    = {Sumpter, David J. T.},
  title     = {The principles of collective animal behaviour},
  journal   = {Philosophical Transactions of the Royal Society B},
  year      = {2006},
  volume    = {361},
  number    = {1465},
  pages     = {5--22},
  doi       = {10.1098/rstb.2005.1733}
}

@article{herbertread2011,
  author    = {Herbert-Read, James E. and Perna, Andrea
               and Mann, Richard P. and Schaerf, Timothy M.
               and Sumpter, David J. T. and Ward, Ashley J. W.},
  title     = {Inferring the rules of interaction of shoaling fish},
  journal   = {Proceedings of the National Academy of Sciences},
  year      = {2011},
  volume    = {108},
  number    = {46},
  pages     = {18726--18731},
  doi       = {10.1073/pnas.1109355108}
}

@article{gudmundsson2017,
  author    = {Gudmundsson, Joachim and Horton, Michael},
  title     = {Spatio-temporal analysis of team sports},
  journal   = {ACM Computing Surveys},
  year      = {2017},
  volume    = {50},
  number    = {2},
  pages     = {22:1--22:34},
  doi       = {10.1145/3054132}
}

@article{buldu2018,
  author    = {{\noopsort{Buldu}}Buld{\'u}, Javier M. and Busquets, Javier
               and Echegoyen, Ignacio and Seirul{\`o}, Franc},
  title     = {Defining a historic football team: using network
               science to analyse {Guardiola's FC Barcelona}},
  journal   = {Scientific Reports},
  year      = {2019},
  volume    = {9},
  pages     = {13602},
  doi       = {10.1038/s41598-019-49969-2}
}

@article{grund2012,
  author    = {Grund, Thomas U.},
  title     = {Network structure and team performance: The case of
               {English Premier League} soccer teams},
  journal   = {Social Networks},
  year      = {2012},
  volume    = {34},
  number    = {4},
  pages     = {682--690},
  doi       = {10.1016/j.socnet.2012.08.004}
}

@misc{SkillCorner2024,
  author       = {{SkillCorner}},
  title        = {{SkillCorner} open broadcast tracking data},
  year         = {2024},
  howpublished = {\url{https://github.com/SkillCorner/opendata}},
  note         = {Accessed August 2026}
}

\end{document}